\documentclass[%
 reprint,
 amsmath,amssymb,
 aps,
 pre,
floatfix,
]{revtex4-2}

\usepackage{graphicx}
\usepackage{lmodern}
\usepackage[T1]{fontenc}
\usepackage{dcolumn}
\usepackage{bm}

\usepackage{amssymb,amsmath,bm}
\usepackage{graphicx}
\usepackage{float}
\usepackage{multirow}
\usepackage[hidelinks]{hyperref}
\usepackage{comment}
\usepackage{xcolor}

\begin{document}

\title{Percolation and contact correlations in fractal polymer networks}

\author{Artem Vergazov}
\affiliation{Skolkovo Institute of Science and Technology, Bolshoy Boulevard 30, Moscow, 121205, Russia.}

\author{Vladimir V. Palyulin}%
\affiliation{Skolkovo Institute of Science and Technology, Bolshoy Boulevard 30, Moscow, 121205, Russia.}

\author{Kirill E. Polovnikov}
\email{kipolovnikov@gmail.com}
\affiliation{Skolkovo Institute of Science and Technology, Bolshoy Boulevard 30, Moscow, 121205, Russia.}
\affiliation{Institute for Physics \& Astronomy, University of Potsdam, 14476 Potsdam-Golm, Germany}

\begin{abstract}
How many spatial contacts between monomers are needed to connect 
a folded polymer on the scale of its entire contour? We address 
this question by considering networks of polymer contacts, 
excluding the bonds along the backbone. As a reference, we 
introduce polymer Poisson--binomial networks, a class of 
inhomogeneous random graphs in which contacts are formed 
independently with probability $P(s)=c_N/s^\gamma$, where $s$ 
is the contour separation and $c_N$ fixes the mean contact 
degree $\langle k\rangle$. The exponent $\gamma=1$ marks 
the boundary between two regimes: for $\gamma\leq1$, the 
network becomes locally tree-like with Poissonian degree 
statistics and exhibits Erd\H{o}s--R\'enyi-like percolation, 
whereas for $\gamma>1$, the underlying contour geometry 
remains relevant in the thermodynamic limit. 
Using fractional Brownian conformations and randomized 
contact networks with identical distributions of contact 
lengths, we show that spatial correlations strongly suppress 
the growth of the largest connected component. 
We demonstrate analytically that the geometry of spatial contacts gives rise to a finite conditional 
probability of triangle closure, even when individual 
contact probabilities become vanishingly small. This leads 
to a nearly universal linear growth of the fraction of 
cycle-closing contacts at small mean degrees, 
$f_{\rm cyc}\simeq15\langle k\rangle/64$, in contrast 
to the cubic onset $f_{\rm cyc}^{\rm ER} \simeq (4/3)\left(\langle k\rangle-1\right)^3$ above the percolation threshold in 
the Erd\H{o}s--R\'enyi graph. Finally, 
analysis of single-cell Hi-C data reveals a substantially 
weaker suppression of connectivity in experimental 
chromatin networks, suggesting a role of coarse-graining 
and sparse contact sampling.
\end{abstract}
\maketitle

\section{Introduction}

The formation of contacts between monomers distant along the 
polymer contour is one of the basic manifestations of polymer 
folding. An important statistical characteristic of a folded polymer 
is the pairwise probability $P(s)$ for two monomers a contour distance $s$ apart to be close to each other in space. For scale-invariant (or, fractal) polymer conformations, this probability typically exhibits a power-law dependence,
\begin{equation}
P(s)\sim s^{-\gamma},
\label{ps}
\end{equation}
where the contact exponent $\gamma$ reflects the 
conformational statistics of the polymer, which 
depend on excluded-volume interactions and 
topological constraints 
\cite{GKh94,DeGennes1979,doi,rubi}. For an ideal 
chain in three dimensions, $\gamma=3/2$, whereas values close 
to unity are indicative of topologically-stabilized 
compact polymer conformations, such as those found in melts 
of unknotted and nonconcatenated rings 
\cite{halverson11,grosberg93,mirny11,grosberg14,halverson14,rosa14,rosa08,Sakaue12,ge16,polovnikovsm18}. Much of our current understanding of the internal organization of such polymers relies on the statistics of pairwise contacts.

Here we address a somewhat different question: What could the 
statistics of pairwise contacts (Eq.~\eqref{ps}) tell us about the collective 
connectivity of a folded polymer? Consider a graph whose 
nodes are monomers and whose edges correspond to spatial 
contacts between non-neighboring monomers. The chemical bonds 
along the backbone are not included in the graph. Clearly, if 
the number of spatial contacts is small, the contact network 
consists of many disconnected clusters. As the number of 
contacts increases, these clusters may merge into a giant 
connected component comprising a finite fraction of the 
chain. How many contacts per monomer $\langle k\rangle$ are needed for such a component to emerge, and how does this number depend on the exponent of the contact probability $\gamma$?

A natural reference for this problem is the classical 
Erd\H{o}s--R\'enyi (ER) random graph 
\cite{Barabasi,BOCCALETTI2006175,Newman_2003,erdos1959,
erdos1960}, where all pairs of nodes are connected 
independently with equal probability. In the limit of an 
infinite graph, a giant connected component emerges when the 
mean node degree exceeds unity, $\langle k\rangle=1$. More generally, for locally 
tree-like random graphs with a prescribed degree distribution 
and in the absence of degree correlations, the emergence of 
a giant component is described by the Molloy--Reed criterion 
\cite{Molloy,newman2001,Callaway_PRL2000}. In a linear polymer, 
however, monomers are parametrized by an intrinsic 
one-dimensional coordinate, and the probability of contact forming between different pairs of monomers (Eq.~\eqref{ps}) can vary substantially.

Random graphs with power-law connection probabilities on a one-dimensional lattice have been extensively studied in the context of long-range percolation 
\cite{newman_schulman1986,aizenman1986,gori2017}. In the polymer problem, it is convenient to consider the mean 
number of contacts per monomer $\langle k\rangle$ as a control parameter and 
adjust the normalization of the contact probability in Eq.~\eqref{ps} accordingly. 

We consider a class of inhomogeneous random graphs 
\cite{bollobas2007} in which contacts between nodes 
$i$ and $j$ are formed independently with probabilities 
given by Eq.~(1), where $s=|i-j|$ is the contour separation. 
Contacts between nearest neighbors along the chain 
are excluded. A similar 
construction has been used as a background model in the 
analysis of chromatin contact networks 
\cite{ulianov21,polovnikovsr20}. Since the degree of a node $i$
is a sum of independent, non-identically distributed 
Bernoulli variables, its distribution is Poisson--binomial. 
We therefore refer to these graphs as polymer 
Poisson--binomial networks (PPBNs).

A simple scaling argument suggests that the exponent 
$\gamma=1$ should play a special role in such networks. 
Indeed, the expected number of contacts of a given monomer 
with monomers at contour separations between $s$ and $2s$ 
scales as $s^{1-\gamma}$. Thus, for $\gamma=1$, each 
logarithmic interval of contour separation contributes 
approximately equally to the total number of contacts. 
For $\gamma>1$, contacts are mostly formed at short 
contour distances, whereas for $\gamma<1$, the largest 
contour scales dominate. As we show below, this distinction 
is also reflected in the percolation threshold in PPBNs.

There is, however, an essential difference between a network of independently placed contacts and the contact network of 
a spatially folded polymer. When two polymer segments approach 
each other in space, a single monomer-monomer contact between segments increases the likelihood of further contacts between the two segments. Such correlations are intrinsic to the spatial geometry of the chain and are not 
captured by $P(s)$ alone. The nonfactorizability of many-body 
contact probabilities in fractal polymer conformations has been studied previously \cite{polovnikov2019}. 
More generally, 
spatial embedding and clustering are known to affect 
percolation in random geometric networks 
\cite{Coniglio77,newman2009,miller2009,gleeson2010,dall_christensen2002}. It is therefore of interest to establish how the correlations between contacts arising from chain folding affect the percolation transition in a polymer network.

A closely related problem was considered by Amit 
et al.~\cite{amit2023}, who established an approximate 
mapping between percolation in fractal spatial 
networks generated by L\'evy flights and long-range 
percolation on a one-dimensional lattice. 
This mapping relies on neglecting correlations 
between individual edges arising from the spatial 
embedding of the nodes. Here, we explicitly 
investigate the consequences of this approximation 
for polymer contact networks by comparing their 
connectivity with that of independent-contact 
networks having the same contact-length statistics.

To this end, we compare contact networks obtained from 
three-dimensional fractional Brownian conformations 
\cite{polovnikovsm18,mandelbrot1968,davies1987,polovnikov2019,polovnikovprl18} 
with randomized networks in which the number of contacts at 
every contour separation $s$ is exactly preserved. This allows 
us to separate the effect of the distribution of contact 
lengths from that of their spatial correlations. We find that 
a spatial polymer requires considerably more contacts to 
connect a given fraction of its monomers than does its 
randomized counterpart. Physically, this difference is due to repeated (i.e., redundant) contacts between the same folded segments and the resulting formation of cycles in the contact network.

A particular motivation for this study comes from the spatial organization of chromosomes \cite{mirnydekker21,dekker16}. 
Chromosome conformation capture experiments, and Hi-C in particular \cite{dekker02,lieberman,rao14}, have revolutionized the field by giving access to the full pairwise statistics $P(i, j)$ of contacts between genomic loci $i$ and $j$. Contact probability exponents close to $\gamma=1$ have been observed over a range of genomic scales and have motivated extensive work 
on fractal and topologically constrained models of chromatin 
\cite{lieberman,polovnikovsm18,polovnikov23prx,polovnikov23pre,
polovnikov-starkov26,halverson11,grosberg93,mirny11,grosberg14,
halverson14,rosa14,rosa08,Sakaue12,polovnikovprl18}. 
The origin and the role of topological constraints in 
chromosome folding remain a matter of debate 
\cite{tavares20,hildebrand24,polovnikov-persp26}. Independently of their microscopic 
origin, the near-unit contact exponents observed in chromatin 
raise the question of whether such scaling is advantageous 
for maintaining connectivity at already a small number of contacts per locus (contact budget). Single-cell Hi-C experiments 
\cite{nagano13,flyamer17,ulianov21} make it possible to 
address this question.

In what follows, we first analyze the degree statistics and percolation properties of PPBNs. We then investigate the effect of spatial contact correlations on component growth in fractal polymer conformations and relate the observed suppression of connectivity to the cyclic organization of contacts between folded segments. Finally, we examine the connectivity of chromosomal contact networks reconstructed from single-cell Hi-C experiments.

\section{Model}

\subsection{Independent polymer contact networks}

Consider a polymer of $2N$ monomers arranged in a ring. 
The ring geometry avoids the end effects and makes all monomers 
statistically equivalent. We construct an undirected random 
graph with the monomers being the nodes and the edges 
representing spatial contacts. The bonds along the polymer 
backbone are excluded from the graph. For each unordered 
pair $(i,j)$, the shorter contour distance is
$s_{ij}=\min\{|i-j|,2N-|i-j|\}$. The edges are drawn 
independently with probabilities
\begin{equation}
P_N(s)=\begin{cases}
0, & s=0,1,\\
c_N s^{-\gamma}, & 2\leq s\leq N,
\end{cases}
\label{eq:ps_model}
\end{equation}
where $\gamma>0$ and $0\leq c_N\leq 2^\gamma$. 
The prefactor $c_N$ controls the contact density, while 
$\gamma$ controls the distribution of contacts along the contour.

The degree of a monomer $i$ is
\begin{equation}
k_i=\sum_{j\neq i}X_{ij},
\label{meank}
\end{equation}
where $X_{ij}=X_{ji}$ is a Bernoulli random variable with 
success probability $P_N(s_{ij})$. For a given monomer, 
the variables in the sum \eqref{meank} are independent but, in general, 
not identically distributed. The degree distribution is 
thus Poisson--binomial. We refer to this graph as a polymer Poisson--binomial network (PPBN).

On the ring, each monomer has two potential contact partners at each distance $2\leq s<N$ and one at $s=N$. Introducing the sum
\begin{equation}
\xi_N(\gamma)=2\sum_{s=2}^{N-1}s^{-\gamma}+N^{-\gamma},
\label{eq:span_sum}
\end{equation}
we obtain the mean degree
\begin{equation}
\langle k\rangle=c_N\xi_N(\gamma).
\label{eq:k_mean}
\end{equation}
In what follows, we take $\langle k\rangle$ as the control parameter and choose
\begin{equation}
c_N=\frac{\langle k\rangle}{\xi_N(\gamma)}.
\label{eq:fixed_mean}
\end{equation}
This normalization allows us to compare networks of different 
sizes and contact exponents at the same mean contact degree,
provided $\langle k\rangle\leq 2^\gamma\xi_N(\gamma)$.

The distinction between the regimes $\gamma<1$ and $\gamma>1$
becomes particularly clear in the limit of long chains, $N \gg 1$. 
At fixed $\langle k\rangle>0$, the asymptotic behavior 
of $c_N$ is
\begin{equation}
c_N\sim
\begin{cases}
\displaystyle\frac{\langle k\rangle(1-\gamma)}
{2N^{1-\gamma}}, & 0<\gamma<1,\\[6pt]
\displaystyle\frac{\langle k\rangle}{2\ln N}, 
& \gamma=1,\\[6pt]
\displaystyle\frac{\langle k\rangle}
{2[\zeta(\gamma)-1]}, & \gamma>1,
\end{cases}
\label{eq:c_asymptotics}
\end{equation}
where $\zeta(\gamma)$ is the Riemann zeta function.
For $\gamma>1$, the contact kernel is summable and $c_N$
approaches a finite value, so that a contact 
network can be defined directly on an infinite chain.
For $\gamma\leq1$, the situation is different: The 
probability of a contact between any two monomers at a 
fixed contour separation vanishes as $N\to\infty$.
Nevertheless, the mean degree remains finite, since the 
decreasing contact probabilities are compensated by the 
increasing number of potential contact partners.
Much as in the sparse Erd\H{o}s--R\'enyi graph, the 
thermodynamic limit is well defined, although the 
characteristic contour length of contacts diverges 
with $N$.

The physical distinction between these regimes can be 
understood by counting the expected number of contacts 
of a monomer with partners at contour separations 
between $s$ and $2s$:
\begin{equation}
\Delta k(s)=2c_N\sum_{r=s}^{2s}r^{-\gamma}
\sim c_N s^{1-\gamma},
\end{equation}
where $1\ll s\ll N$. For $\gamma<1$, the contact budget 
is dominated by the largest contour scales, whereas 
for $\gamma>1$ it is governed by short contour 
separations. The marginal case $\gamma=1$ corresponds 
to an equal contribution from each logarithmic interval 
of contour separation.

The variance of the degree distribution is
\begin{equation}
\sigma^2=\langle k\rangle-c_N^2\xi_N(2\gamma)
=\langle k\rangle-\langle k\rangle^2
\frac{\xi_N(2\gamma)}{\xi_N^2(\gamma)}.
\label{eq:k_var}
\end{equation}
For $\gamma\leq1$, all individual contact probabilities 
vanish as $N\to\infty$, and the degree distribution 
converges to a Poisson distribution of mean 
$\langle k\rangle$. For $\gamma>1$, the correction to 
the Poisson variance remains finite, and the degree 
distribution is sub-Poissonian.

Importantly, the PPBN retains the contour dependence of pairwise contact probabilities but neglects the correlations between contacts due to spatial folding. It therefore provides a reference for comparison of the connectivity of spatial polymer conformations.

\subsection{Spatial polymers and randomized contact networks}
\label{sec:fbm}

To investigate the effect of spatial correlations between 
contacts, we consider polymer conformations generated by 
three-dimensional fractional Brownian motion (fBM) 
\cite{mandelbrot1968,davies1987,polovnikovsm18,polovnikov2019,lobashev25}.
For an open chain of $N$ monomers with spatial coordinates 
$\{\mathbf{r}_i\}_{i=1}^{N}$, the mean-squared distance 
between two monomers scales as
\begin{equation}
\left\langle |\mathbf{r}_{i+s}-\mathbf{r}_i|^2
\right\rangle=b^2s^{2H},
\label{fbm}
\end{equation}
where $H\in(0,1)$ is the Hurst exponent and $b$ is the 
root-mean-squared bond length \cite{polovnikovsm18}. Two non-neighboring monomers 
are considered to be in contact if their spatial separation 
is smaller than a contact radius $a$. The adjacency matrix 
of the resulting contact network is thus defined as
\begin{equation}
A_{ij}(a)=
\begin{cases}
1, & |i-j|\geq 2,\quad 
|\mathbf{r}_i-\mathbf{r}_j|<a,\\
0, & \text{otherwise}.
\end{cases}
\end{equation}
Since the spatial displacement between two monomers is 
Gaussian, in the limit $a\ll bs^H$ the contact probability 
scales as \cite{polovnikovsm18}
\begin{equation}
P(s)\sim \left(\frac{a}{b}\right)^3s^{-3H}.
\end{equation}
The contact exponent is therefore $\gamma=3H$. We emphasize that fBM conformations are phantom polymers,
so that values $H\le1/3$, corresponding to $\gamma \le 1$, are accessible. The effects of excluded-volume interactions on the conformational 
and topological properties of fBM polymers have been 
investigated in \cite{astakhov21}. In particular, $H=1/3$ corresponds to the marginal contact exponent 
$\gamma=1$, while $H=1/2$ recovers the statistics of an 
ideal chain. We vary the contact density by changing the contact radius $a$ for a given polymer conformation, without altering the conformation itself.

Unlike in PPBNs, contacts in a spatial polymer are 
generally correlated for any $H$: When two segments approach each other in space, several contacts between their constituent monomers 
may form simultaneously. To distinguish the effect of these 
correlations from that of the contact-length distribution, 
we build two reference networks for each polymer 
conformation and contact radius.

Let
\begin{equation}
m_s=\sum_{i=1}^{N-s}A_{i,i+s}
\label{ms}
\end{equation}
be the number of contacts at contour separation $s$, so 
that the empirical contact probability is
\begin{equation}
\widehat{P}(s)=\frac{m_s}{N-s}.
\end{equation}
The total number of contacts and the mean degree of the 
spatial polymer are then given by
\begin{equation}
m=\sum_{s=2}^{N-1}m_s,\qquad
\langle k\rangle=\frac{2m}{N}.
\label{m}
\end{equation}

(i) \textit{Independent-contact network.---}
Each non-neighboring pair $(i,j)$ is connected independently 
with probability $\widehat{P}(|i-j|)$. This construction 
defines an open-chain analogue of the PPBN with an 
empirical rather than a prescribed power-law contact 
kernel. At each separation $s$, the expected number of contacts is $m_s$, so the expected mean degree also matches that of the spatial polymer.

(ii) \textit{Length-preserving shuffle.---}
For each contour separation $s$, we randomly select exactly $m_s$ pairs from the $N-s$ possible pairs $(i,i+s)$. This procedure 
preserves exactly the number of contacts at every contour separation and, thus, the mean degree of the original network.

Both constructions randomize the positions of contacts 
along the polymer contour while retaining their length 
statistics. The second construction additionally eliminates fluctuations in the number of contacts at each separation. Comparison of the real spatial polymer with these reference networks allows us to investigate the contribution of spatial contact correlations to global connectivity at a fixed contact-length spectrum.

\section{Results}

\subsection{Percolation in independent polymer contact networks}

We first consider the emergence of global connectivity in 
the PPBN as the mean contact degree $\langle k\rangle$ 
increases. Let $G$ denote the fraction of monomers belonging 
to the largest connected component of the network. 
In the thermodynamic limit, percolation corresponds to 
the emergence of a giant connected component (GCC), 
for which $G$ approaches a finite limit as $N\to\infty$.

For random networks with uncorrelated degrees and a locally 
tree-like structure, the emergence of a GCC is governed 
by the Molloy--Reed (MR) criterion 
\cite{Molloy,newman2001,Callaway_PRL2000},
\begin{equation}
\frac{\langle k(k-1)\rangle}{\langle k\rangle}>1.
\label{eq:MR_general}
\end{equation}
The left-hand side is the mean excess degree, i.e., 
the expected number of outgoing edges from a node 
reached by following a randomly chosen edge, excluding 
the edge along which the node was reached. 

Using the relation
$\langle k(k-1)\rangle=\langle k\rangle^2
-\langle k\rangle+\sigma^2$
and the degree variance given by Eq.~\eqref{eq:k_var}, 
we obtain
\begin{equation}
\frac{\langle k(k-1)\rangle}{\langle k\rangle}
=\langle k\rangle
\left[1-\frac{\xi_N(2\gamma)}{\xi_N^2(\gamma)}\right].
\end{equation}
Equating this expression to unity yields the MR estimate 
of the critical mean degree,
\begin{equation}
k_{\rm MR}(2N,\gamma)
=\left[1-\frac{\xi_N(2\gamma)}
{\xi_N^2(\gamma)}\right]^{-1}.
\label{eq:k_crit}
\end{equation}
For finite $N$, the estimate is greater than unity, 
reflecting the sub-Poissonian character of the degree 
statistics.

\begin{figure*}[!tbp]
\centering
\includegraphics[width=\textwidth]{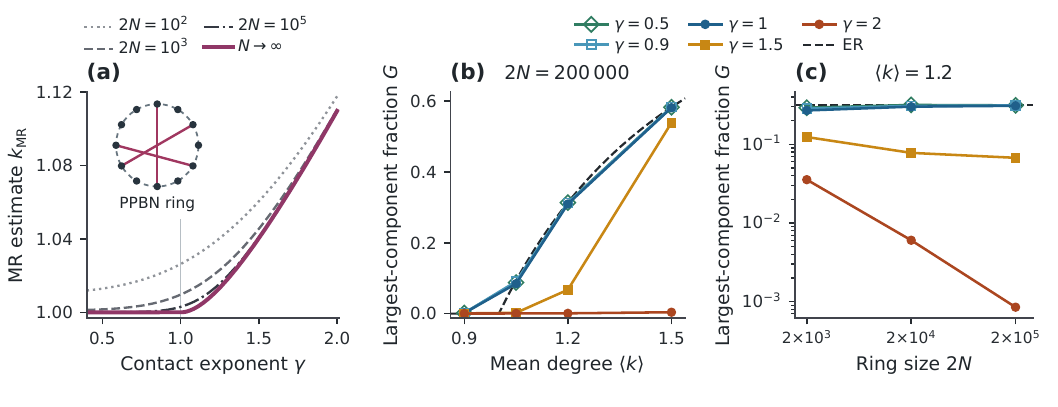}
\caption{\textbf{Percolation in independent polymer contact networks.}
(a) Molloy--Reed estimate $k_{\rm MR}$ from Eq.~\eqref{eq:MR_limit}.
In the PPBN ring inset, dots are monomers, the dashed circle traces the contour, and chords are independently drawn contacts.
(b) Largest-component fraction $G$ versus expected mean degree for a ring
of $2N=200\,000$ monomers. (c) Size dependence at $\langle k\rangle=1.2$.
Black dashed lines in (b,c) give the ER prediction \cite{newman2001}.
Points are means over 30 independent PPBN realizations.
Error bars show one standard error of the mean and are smaller than the symbols.}
\label{fig:ring_gcc}
\end{figure*}

In the thermodynamic limit, the behavior of 
$k_{\rm MR}$ is governed by the convergence of the 
contact kernel. For $\gamma\leq1$, the sum 
$\xi_N(\gamma)$ diverges. Since 
$\xi_N(2\gamma)\leq\xi_N(\gamma)$, the correction in 
Eq.~\eqref{eq:k_crit} vanishes as $N\to\infty$. 
For $\gamma>1$, both sums converge, yielding
\begin{equation}
\lim_{N\to\infty}k_{\rm MR}
=
\begin{cases}
1, & 0<\gamma\leq1,\\[4pt]
\displaystyle
\left[1-\frac{\zeta(2\gamma)-1}
{2[\zeta(\gamma)-1]^2}\right]^{-1},
& \gamma>1.
\end{cases}
\label{eq:MR_limit}
\end{equation}
The exponent $\gamma=1$ thus marks the boundary between 
two regimes of degree statistics [Fig.~\ref{fig:ring_gcc}(a)]. 
For $\gamma\leq1$, the normalization at fixed mean degree 
ensures that all individual contact probabilities vanish 
in the thermodynamic limit. Not only does the degree 
distribution become Poissonian, but the probability 
that a given monomer belongs to a cycle of any fixed 
length also vanishes. The network thus becomes locally 
tree-like, despite the strong dependence of contact 
probabilities on the contour separation.
The assumptions underlying the MR
criterion are thus asymptotically justified, suggesting
the recovery of the ER percolation threshold.
For $\gamma>1$, in contrast, 
individual contact probabilities at short contour 
separations remain finite in the thermodynamic limit, 
allowing for the formation of local cycles and 
violating the locally tree-like approximation.


To examine the actual growth of the largest component, 
we generate PPBNs with different contact exponents and 
mean degrees [Fig.~\ref{fig:ring_gcc}(b)]. As a reference, 
we use the GCC fraction of the ER random graph, given 
in the thermodynamic limit by the nonzero solution of
\begin{equation}
G_{\rm ER}=1-\exp(-\langle k\rangle G_{\rm ER})
\label{eq:ER_gcc}
\end{equation}
for $\langle k\rangle>1$, and $G_{\rm ER}=0$ otherwise
\cite{newman2001}.
For $\gamma\leq1$, the numerical results are close to 
the ER prediction. 
For larger contact exponents, however, 
the growth of the largest component is progressively 
suppressed. More importantly, the numerical results 
suggest that the MR criterion underestimates the 
percolation threshold for $\gamma>1$. To illustrate 
this, we examine the dependence of $G$ on the system 
size at a fixed mean degree $\langle k\rangle=1.2$, 
which exceeds the MR estimate for all contact exponents 
considered [Fig.~\ref{fig:ring_gcc}(c)]. While for 
$\gamma\leq1$ the largest-component fraction approaches 
the ER value, for $\gamma=1.5$ and, more markedly, for 
$\gamma=2$, it decreases with increasing system size. 
This behavior suggests that the MR condition is not 
sufficient for the emergence of a GCC in these networks for $\gamma>1$.

The limitations of the MR criterion can be understood 
in terms of the underlying one-dimensional geometry. 
Although individual contacts are statistically independent, 
their probabilities depend on the contour separation. 
For $\gamma>1$, contact probabilities at short contour 
separations remain finite as $N\to\infty$, and the 
resulting network is not locally tree-like. In particular, 
the exploration of a connected component may repeatedly 
lead to previously visited nodes through local cycles. 
Physically, the mean excess degree in Eq.~\eqref{eq:MR_general} overestimates the effective  branching factor governing the growth of connected components.

Indeed, the PPBN with $\gamma>1$ belongs to the class of one-dimensional long-range percolation models 
\cite{newman_schulman1986,aizenman1986,gori2017}.
A particularly illustrative case is $\gamma=2$, for which 
the MR estimate (Eq.~\eqref{eq:MR_limit}) gives $k_{\rm MR}\approx1.11$. For $c_N\leq1$, the rigorous result of Aizenman and Newman 
\cite{aizenman1986}, however, excludes percolation, which in our model corresponds to degree $2(\zeta(2)-1)\approx1.29$. 

Notably, at the maximal admissible 
amplitude $c_N=2^\gamma$, contacts at contour 
separation $s=2$ become deterministic, connecting 
all even and all odd monomers, respectively. 
In contrast to the model of \cite{aizenman1986}, this largest $c_N$ guarantees percolation for any $\gamma>1$ and 
provides an upper bound on the critical mean degree, 
\begin{equation}
\langle k\rangle\leq \langle k\rangle_{\rm max}= 2^{\gamma+1}[\zeta(\gamma)-1]; \quad \gamma>1.    
\end{equation}
For PPBNs with $\gamma>2$, the above upper bound is attained exactly: since 
$s^2P(s)\to0$ as $s\to\infty$, the Aizenman--Newman 
condition excludes percolation at any 
$c_N<2^\gamma$, for which all contact 
probabilities remain strictly below unity.

The above analysis establishes a reference for the 
connectivity of polymer contact networks in the absence 
of correlations between contacts. In a spatially folded 
polymer, however, the formation of one contact may 
facilitate the formation of other contacts between 
neighboring monomers. In what follows, we investigate 
how these correlations modify the growth of connected 
components at a given contact-length distribution.

\subsection{Suppression of connectivity by spatial contact correlations}

In the preceding subsection, we considered polymer contact 
networks in which the probabilities of individual contacts 
depend on the contour separation, but the contacts themselves 
are statistically independent. In a real (i.e. spatially organized) polymer chain, however, the positions of monomers are correlated, and so are the 
contacts between them. The question is then whether 
the contact probability $P(s)$ alone is sufficient to describe 
the connectivity of a folded polymer.

To address this question, we compare the growth of the largest 
connected component in spatial polymers generated by fBM (Eq.~\eqref{fbm})
with that in the two randomized reference networks introduced 
in Model Section B. For each of the four contact exponents 
$\gamma=0.75$, $1$, $1.25$, and $1.5$, we generate 20 
independent polymer conformations of $N=10^5$ monomers. 
By increasing the contact radius, we follow the growth of 
the largest component on each conformation. At each mean 
degree, the corresponding contact network is randomized 
either by sampling contacts independently with the empirical 
probability $\widehat{P}(s)$ (empirical PPBN) or by redistributing contacts 
along the contour while keeping their lengths fixed.

\begin{figure}[!tbp]
\centering
\includegraphics[width=\columnwidth]{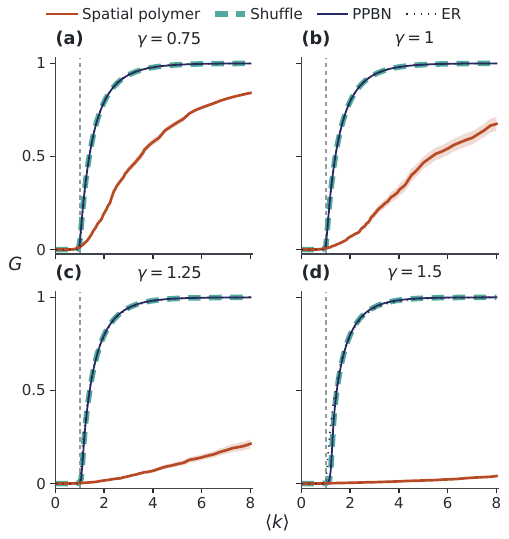}
\caption{\textbf{Suppression of connectivity by spatial correlations in polymer contact networks.}
Largest-component fraction $G$ for fBM chains of $N=10^5$ monomers and two controls at four contact exponents $\gamma=3H$. The shuffle (thick dashed line) preserves the number of contacts at each contour separation $s$. The thin solid line shows the PPBN curve. For each $\gamma$, the three curves show means over 20 conformations. Shaded bands indicate one standard error of the mean. The dotted curve shows the ER prediction.
The vertical line marks $\langle k\rangle=1$.}
\label{fig:polymer_percolation}
\end{figure}

Figure~\ref{fig:polymer_percolation} shows the resulting 
largest-component fraction $G$ as a function of the mean 
contact degree. For all four exponents, the curves obtained 
for the empirical PPBN and the length-preserving shuffle 
nearly coincide. Thus, for the system size and contact 
densities considered here, fluctuations in the number of 
contacts at a given contour separation have little effect 
on the growth of the largest component in the randomized 
networks.

The behavior of the spatial polymer is markedly different. 
While in the randomized networks a large fraction of the 
chain becomes connected shortly above unit mean degree, 
the largest component in the spatial polymer grows much 
more slowly. This is particularly evident at the marginal 
exponent $\gamma=1$ [Fig.~\ref{fig:polymer_percolation}(b)]. 
At $\langle k\rangle=2$, the largest component comprises 
only $(7.0\pm0.7)\%$ of the monomers in the spatial polymer, 
compared with approximately $79.6\%$ in both randomized 
networks. Even at $\langle k\rangle=4$, the largest-component 
fraction in the spatial polymer is only $0.319\pm0.031$, 
whereas in the length-preserving shuffle it reaches 
$0.9801\pm0.0001$.

The difference between the spatial polymers and their 
randomized counterparts becomes more pronounced as $\gamma$ 
increases. While the randomized networks exhibit rather 
similar component-growth curves across the four exponents, 
the growth of the largest component in the spatial polymers 
depends strongly on $\gamma$. In particular, for an ideal 
chain ($H=1/2$, $\gamma=3/2$), the largest component 
comprises only a tiny fraction of the chain even at mean 
degrees considerably exceeding unity 
[Fig.~\ref{fig:polymer_percolation}(d)].

Note that, for a given polymer conformation and contact 
radius, the spatial network and its length-preserving 
shuffle contain exactly the same number of contacts $m_s$ at 
every contour separation $s$ (see Eq.~\eqref{ms}). The slower growth of the largest 
component in a spatial polymer cannot, therefore, be 
attributed to a shortage of long-range contacts. It is rather their arrangement along the polymer contour that weakens their ability to connect distant parts of the chain. This observation suggests that a substantial 
fraction of contacts in a spatial polymer \textit{are redundant} 
from the viewpoint of global connectivity. Below we 
investigate the physical origin of this redundancy.

\subsection{Contact redundancy and correlations between folded segments}

\begin{figure}[!tbp]
\centering
\includegraphics[width=\columnwidth]{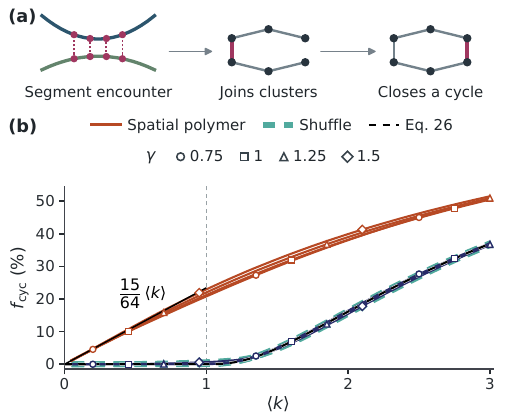}
\caption{\textbf{Physical origin of contact redundancy.}
(a) A single encounter between two polymer segments can form several contacts (left). If each segment is already connected internally, the first contact joins the clusters (middle) and the next closes a cycle (right). (b) Fraction of contacts that close a cycle, $f_{\rm cyc}$, vs mean contact degree $\langle k \rangle$. Orange curves show spatial fBM polymers. Thick dashed teal curves show the shuffles, which preserve the number of contacts at each contour separation $s$. Thin solid blue curves show PPBNs, in which contacts are drawn independently with the probability $P(s)$. Curves are means over 20 conformations at $N=10^5$. Symbols distinguish the four exponents. The eight blue and teal curves nearly coincide with the black dashed ER prediction [Eq.~\eqref{eq:ER_cycle_fraction}]. The black line shows the low-density polymer prediction $f_{\rm cyc}\simeq(15/64)\langle k\rangle$ [Eq.~\eqref{eq:fbm_cycle_fraction}]. The vertical dashed line marks $\langle k \rangle = 1$.}
\label{fig:contact_redundancy}
\end{figure}

The formation of spatial contacts in a polymer is a 
collective process. When two segments of the chain 
approach each other in space, several pairs of monomers 
belonging to these segments may come into contact 
[Fig.~\ref{fig:contact_redundancy}(a)]. The resulting 
contacts are correlated and need not contribute equally 
to the growth of connected components. Consider, for 
instance, two segments that are already connected 
internally through folding contacts. While the first 
contact between them merges two connected components, 
subsequent contacts merely introduce cycles into the 
resulting component.

To quantify this effect, we consider the cycle rank of the contact network \cite{cohen2010complex},
\begin{equation}
r_{\rm cyc}=m-N+n_{\rm comp},
\label{eq:cycle_budget}
\end{equation}
where $m$ is the total number of edges (Eq.~\eqref{m}) and 
$n_{\rm comp}$ is the number of connected components, 
including isolated monomers. 
Alternatively, the cycle rank can be expressed as a 
sum over all connected components of the network,
\begin{equation}
    r_{\rm cyc}=\sum_{\alpha=1}^{n_{\rm comp}}
    (m_\alpha-N_\alpha+1),
\end{equation}
where $m_\alpha$ and $N_\alpha$ are the numbers of 
edges and vertices in component $\alpha$, respectively. 
Since a tree contains exactly one fewer edge than 
vertices, $m_\alpha=N_\alpha-1$, tree components do 
not contribute to the cycle rank. In particular, 
the cycle rank of a forest (a collection of disjoint 
trees) is zero.
Thus, starting from 
$N$ isolated nodes, exactly $N-n_{\rm comp}$ edge 
additions are needed to obtain a network with 
$n_{\rm comp}$ components. The remaining edge additions 
close cycles without changing the number of components. 
The ratio
\begin{equation}
f_{\rm cyc}=\frac{r_{\rm cyc}}{m}
\end{equation}
therefore measures the fraction of contacts redundant 
with respect to the merging of connected components. 

\textit{Analytical results}. As a reference, let us calculate the fraction of 
cycle-closing edges in the ER random graph. Above 
the percolation threshold, the subgraph outside the 
GCC behaves as a subcritical ER graph with mean 
degree $\langle k\rangle(1-G)<1$. Its components 
are predominantly trees, while the number of cycles 
remains finite on average in the thermodynamic limit. 
Thus, to leading order in $N$, only the GCC contributes 
to the cycle rank,
\begin{equation}
    r_{\rm cyc}\simeq m_{\rm GCC}-NG,
\end{equation}
where $m_{\rm GCC}$ is the number of edges in the GCC.
A randomly chosen edge belongs to a finite component 
if neither of its endpoints connects to the GCC 
through its remaining edges, which occurs with 
probability $(1-G)^2$. Hence, 
$m_{\rm GCC}\simeq m[1-(1-G)^2]$. Using 
$m=N\langle k\rangle/2$, we obtain
\begin{equation}
    f_{\rm cyc}^{\rm ER}
    =2G-G^2-\frac{2G}{\langle k\rangle},
    \label{eq:ER_cycle_fraction}
\end{equation}
where $G$ is given by the ER self-consistency equation, Eq.~\eqref{eq:ER_gcc}.
Below the percolation threshold, $f_{\rm cyc}^{\rm ER}$ vanishes in the thermodynamic limit. Just above the threshold, 
expansion in $\langle k\rangle-1$ yields
\begin{equation}
    f_{\rm cyc}^{\rm ER}\simeq
    \frac{4}{3}(\langle k\rangle-1)^3.
\label{cubf}
\end{equation}
Thus, while the GCC grows linearly with 
$\langle k\rangle-1$, the fraction of cycle-closing 
edges grows cubically.

The situation is qualitatively different in spatial 
polymer networks, where even rare contacts can give 
rise to cycles with a finite conditional probability. 
Consider three mutually non-neighboring monomers 
$i$, $j$, and $l$ and the conditional probability 
of triangle closure,
\begin{equation}
C_{ijl}=\Pr(A_{jl}=1\mid A_{ij}=1,A_{il}=1).
\end{equation}
In a PPBN, the statistical independence of contacts 
implies $C_{ijl}=P(s_{jl})$, which vanishes in the 
thermodynamic limit for $\gamma\leq1$.

In a spatial polymer, however, the existence of 
the two contacts constrains monomers $j$ and $l$ 
to lie within a sphere of radius $a$ centered at 
monomer $i$. For Gaussian polymer conformations, 
the joint probability density of the displacement 
vectors $\mathbf{u}=\mathbf{r}_j-\mathbf{r}_i$ and 
$\mathbf{v}=\mathbf{r}_l-\mathbf{r}_i$ can be 
approximated by a constant within the contact 
spheres, provided that $a$ is sufficiently small 
compared to the characteristic scales of the joint 
displacement distribution. The conditional probability 
of triangle closure is then determined entirely 
by geometry,
\begin{equation}
C_{ijl}\simeq
\frac{1}{V_a^2}
\int_{|\mathbf{u}|<a}d^3u
\int_{|\mathbf{v}|<a}d^3v\,
\mathbb{I}(|\mathbf{u}-\mathbf{v}|<a)
=\frac{15}{32},
\label{eq:triangle_closure}
\end{equation}
where $V_a=4\pi a^3/3$. The same geometrical factor 
appears in the clustering coefficient of 
three-dimensional random geometric graphs 
\cite{dall_christensen2002}.

Remarkably, this result does not require the contact 
radius to vanish. At any fixed $a$, when all three 
contour separations increase proportionally to $s$, 
the self-similarity of fBM ensures that the ratio 
$a/(bs^H)$ vanishes as $s\to\infty$. Thus, even for 
monomers arbitrarily distant along the polymer 
contour, the conditional probability of triangle 
closure remains finite, although the individual 
contact probabilities become arbitrarily small. 
This property is in sharp contrast to independent-contact 
networks and illustrates the geometrical origin 
of contact redundancy in spatial polymers.

The geometrical probability of triangle closure can 
be related to the cycle rank $f_{\rm cyc}$ in the regime of small 
contact densities, where triangles provide the leading 
contribution to the cycle rank. Indeed, the formation 
of a connected configuration of $q$ monomers constrains 
$q-1$ relative displacement vectors to a spatial 
region of characteristic size $a$. For Gaussian 
polymer conformations, the corresponding probability 
scales as $a^{3(q-1)}$. Thus, triangles appear at 
order $a^6$, whereas longer cycles and configurations 
involving linearly dependent triangles appear at 
higher orders in $a$.

Let us first pay attention to the marginal fBM polymer with 
$\gamma=1$ ($H=1/3$), which is of particular interest 
in view of the percolation properties of PPBNs 
discussed above. Consider three monomers 
in an open chain of $N$ monomers, ordered along the 
contour and separated by successive contour distances 
$s$ and $t$. To the leading logarithmic order, the two 
successive contacts form with probability 
$P(s)P(t)\simeq c_N^2/(st)$, since the dominant 
contribution comes from well-separated contour scales, 
for which the correlation between the corresponding 
displacement vectors vanishes. The conditional 
probability of forming the third contact is then 
$15/32$, Eq.~\eqref{eq:triangle_closure}.

Summing over all triples, we obtain the expected 
number of triangles
\begin{equation}
    T\simeq\frac{15}{32}c_N^2
    \sum_{\substack{s,t\geq2\\s+t<N}}
    \frac{N-s-t}{st}
    \simeq\frac{15}{32}Nc_N^2\ln^2 N.
\end{equation}
Using $m\simeq Nc_N\ln N$ and 
$\langle k\rangle\simeq 2c_N\ln N$, we obtain, to 
leading order in the mean contact degree,
\begin{equation}
    f_{\rm cyc}\simeq\frac{T}{m}
    \simeq\frac{15}{64}\langle k\rangle.
    \label{eq:fbm_cycle_fraction}
\end{equation}
Remarkably, the same result holds for the ideal 
Gaussian chain ($\gamma=3/2$), and the corrections 
for the other contact exponents considered here 
do not exceed 4\% (see Appendix). 
Thus, in contrast to the cubic onset of cycle 
formation above the percolation threshold in the 
ER graph (Eq.~\eqref{cubf}), the geometrical 
correlations between spatial contacts give rise 
to a nearly universal linear growth of the cycle 
fraction at small contact densities.

\textit{Numerics}. Figure~\ref{fig:contact_redundancy}(b) shows the results of numerical experiments on $f_{\rm cyc}$ for spatial polymers and their randomized counterparts. A substantial fraction of contacts 
in spatial polymers close cycles even at small 
mean degrees, whereas cycles are nearly absent 
in the randomized networks below unit mean degree.
At $\gamma=1$ and 
$\langle k\rangle=1$, the fraction of cycle-closing 
contacts is $21.2\%$ in the spatial polymer, compared 
with $0.039\%$ in the length-preserving shuffle and 
$0.038\%$ in the empirical PPBN.

The PPBN and the shuffled networks closely follow our analytical prediction, Eq.~\eqref{eq:ER_cycle_fraction}. For all four exponents, both controls agree with the prediction to within one percentage point at every mean degree shown. The initial slopes of the four spatial polymer curves also recapitulate the predicted value of $15/64$ from Eq.~\eqref{eq:fbm_cycle_fraction}.

In full agreement with the theory, the dependence of $f_{\rm cyc}$ on the contact exponent $\gamma$ is rather weak. At $\langle k\rangle=1$, 
its value in spatial polymers varies only between $20.8\%$ 
and $22.9\%$ across the four exponents considered. 
This is in contrast to the pronounced dependence of 
the largest-component fraction on $\gamma$ observed 
in Fig.~\ref{fig:polymer_percolation}. The cycle rank 
alone does not distinguish between these cases. 
It is therefore instructive to examine how contacts 
are clustered along the chain contour.

To this end, we coarse-grain the polymer by partitioning 
its contour into contiguous blocks of $S$ monomers. 
Let $M_{\alpha\beta}$ denote the number of microscopic 
contacts between blocks $\alpha$ and $\beta$,
\begin{equation}
M_{\alpha\beta}=
\sum_{i\in B_\alpha}\sum_{j\in B_\beta}A_{ij},
\qquad \alpha\neq\beta,
\end{equation}
where $B_\alpha$ denotes the set of monomers belonging 
to block $\alpha$. We distinguish two quantities: 
the total number of inter-block contacts,
\begin{equation}
m_{\rm inter}=\sum_{\alpha<\beta}M_{\alpha\beta},
\end{equation}
and the number of distinct block pairs connected by 
at least one contact,
\begin{equation}
n_{\rm pair}=\sum_{\alpha<\beta}
\mathbb{I}(M_{\alpha\beta}>0),
\end{equation}
where $\mathbb{I}$ is the indicator function. 
The ratio $m_{\rm inter}/n_{\rm pair}$ gives the mean 
multiplicity of contacts between  block pairs.

\begin{figure}[!htbp]
\centering
\includegraphics[width=\columnwidth]{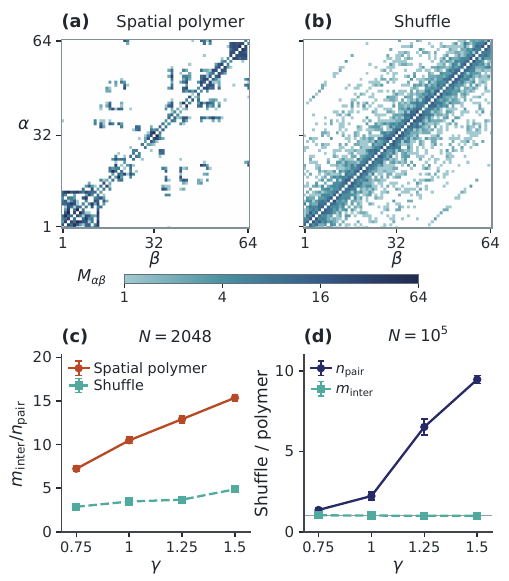}
\caption{\textbf{Contact multiplicity between polymer segments.}
(a, b) Inter-block contact counts $M_{\alpha\beta}$ for a spatial polymer and its length-preserving shuffle, on a common color scale. Both maps use $N=2048$, $S=32$, and $\gamma=1$.
(c) Mean number of contacts per occupied block pair for $N=2048$ and $S=32$.
(d) Shuffle-to-polymer ratios for the number of occupied block pairs $n_{\rm pair}$ and the number of inter-block contacts $m_{\rm inter}$ at $N=10^5$.
The target mean degree is four throughout. Points and error bars show means and one standard error over 12 conformations per exponent in (c) and 10 in (d).}
\label{fig:block_contacts}
\end{figure}

Panels (a) and (b) of Fig.~\ref{fig:block_contacts} show the
coarse-grained contact matrices $M_{\alpha\beta}$ of a spatial polymer 
and its length-preserving shuffle for $N=2048$, 
$\gamma=1$, $\langle k\rangle=4$, and $S=32$. 
Both networks contain exactly 4096 contacts with 
identical contour length distributions. Yet their coarse-grained 
contact matrices differ considerably. In the spatial 
polymer, contacts are concentrated between relatively 
few pairs of blocks, whereas in the shuffled network 
they are distributed over a much larger number of 
block pairs. In this example, 2907 inter-block contacts 
in the spatial polymer occupy only 276 distinct 
block pairs, while 2861 inter-block contacts in its 
shuffled counterpart occupy 867 pairs.

At $\gamma=1$, an occupied block pair carries on average
$10.5$ contacts in the polymer and $3.5$ in its shuffle
[Fig.~\ref{fig:block_contacts}(c)]. For each longer chain ($N=10^5$),
we find the contour span of each monomer's longest contact, counting
zero for isolated monomers. The mean of these spans sets the block size
$S$ for the polymer and its shuffle. The number of inter-block contacts
changes little after shuffling, but the shuffle connects $1.35$ times as
many distinct block pairs at $\gamma=0.75$ and $9.46$ times as many
at $\gamma=1.5$ [Fig.~\ref{fig:block_contacts}(d)].

These results suggest a simple physical picture of 
connectivity in a folded polymer. A spatial encounter 
between two segments may generate a whole bundle of cyclic contacts. Although these contacts may span 
large contour distances, they repeatedly link the 
same regions of the chain. Consequently, the number 
of distinct segment pairs connected by spatial 
contacts can be considerably smaller than one would 
expect from the picture of independently placed 
contacts.

\begin{figure}[!htbp]
\centering
\includegraphics[width=\columnwidth]{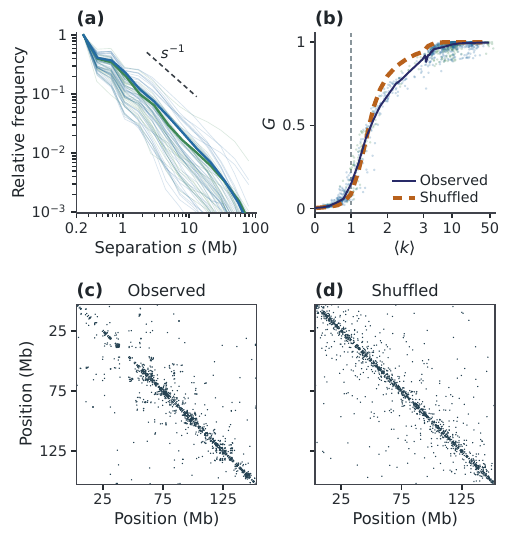}
\caption{\textbf{Chromatin connectivity.}
(a) Contact probability $P(s)$ of single-cell Hi-C matrices at 200~kb resolution \cite{flyamer17}. Thin curves show individual cells and thick curves are the averages (SN in blue, NSN in green). The dashed line with slope $-1$ is shown for visual reference. (b) Each dot is one chromosome in one oocyte, colored as in (a). Solid and dashed curves show the median largest-component fraction $G$ within each interval of $\langle k \rangle$. For the dashed curve, we first perform 100 shuffles of each map. The vertical line marks $\langle k\rangle=1$. The degree axis is linear up to three and logarithmic above it. (c, d) Contact maps of chromosome 7 in one oocyte (GSM2110003) before and after one shuffle. Both maps contain 747 contacts among 747 bins ($\langle k\rangle=2$) and share the same genomic coordinates.}
\label{fig:hic}
\end{figure}

\subsection{Connectivity of single-cell chromatin contact networks}

An experimentally relevant example of polymer contact 
networks is provided by single-cell Hi-C measurements 
of chromatin organization. Numerous studies have reported 
a contact exponent $\gamma$ close to unity over a range 
of genomic scales 
\cite{lieberman,halverson14,polovnikov23prx,
polovnikov-starkov26,ulianov21}, suggestive of compact, 
space-filling polymer conformations. In light of the above 
results, the proximity of the contact exponent to its 
marginal value raises two questions. How many spatial 
contacts per genomic locus are needed to connect a 
substantial fraction of a chromosome? To what extent 
is chromosome connectivity affected by correlations 
between contacts?

To address these questions, one needs contact maps of 
individual chromosomes rather than contact probabilities 
averaged over a population of cells, since contacts 
observed in different cells need not coexist in a single 
polymer conformation. Here, we analyze single-cell Hi-C 
data from mouse oocytes obtained by Flyamer \textit{et al.} 
\cite{flyamer17}. The dataset comprises 46 
surrounded-nucleolus (SN) and 25 non-surrounded-nucleolus 
(NSN) oocytes, representing two distinct states of 
chromatin organization. For each chromosome in each cell, 
we construct an undirected contact network at a genomic 
resolution of 200~kb, with nodes corresponding to genomic 
bins and edges representing detected contacts between 
non-neighboring bins. The choice of a relatively large 
bin size is deliberate: it is comparable to or larger 
than the characteristic size of loops generated by loop 
extrusion in mammalian chromatin 
($\lambda\approx100$--$200$~kb) \cite{polovnikov23prx}. 
We thus probe chromosome connectivity at a scale at which 
the fine structure of individual extruded loops is largely 
unresolved. As in the polymer models considered above, 
we characterize each network by its mean contact degree 
$\langle k\rangle=2m/N$ and the largest-component 
fraction $G$.

Figure~\ref{fig:hic}(a) shows the contact statistics 
as a function of genomic separation for the two groups 
of oocytes. Over a range of genomic separations, 
the decay is close to $s^{-1}$, with a steeper decay 
at larger separations. A weak shoulder is observed 
at separations corresponding to the first few bins, 
consistent with the characteristic modification of 
contact scaling by loop extrusion in fractal polymer 
conformations \cite{polovnikov23prx,polovnikov-starkov26,
polovnikov23pre,slavov23}.

The number of contacts detected in single-cell Hi-C 
experiments varies considerably between cells 
\cite{ulianov21,imakaev12,Lajoie15,galitsyna21}. 
We therefore obtain an ensemble of chromosomal contact 
networks spanning a broad range of mean degrees 
[Fig.~\ref{fig:hic}(b)]. To assess the effect of 
correlations between contacts, we apply the length-preserving 
shuffle introduced above to each chromosomal contact 
matrix. This procedure preserves the number of contacts 
$m_s$ at every genomic separation $s$ and hence the 
mean degree, while randomizing their positions along 
the chromosome.

For both the observed and shuffled networks, the 
largest-component fraction starts to grow rapidly 
around $\langle k\rangle=1$. The two curves nearly 
coincide at small mean degrees, whereas at intermediate 
mean degrees the largest component is systematically 
larger in the shuffled networks. At 
$\langle k\rangle\approx2$, the largest component 
comprises approximately $70\%$ of the chromosome in 
the observed networks and $80\%$ in their shuffled 
counterparts. At larger mean degrees, the difference 
between the two curves diminishes as $G$ approaches 
unity.

An example of the redistribution of contacts upon 
shuffling is shown in Fig.~\ref{fig:hic}(c,d). 
The observed contact map exhibits pronounced variations 
in contact density along the chromosome, whereas 
shuffling distributes the contacts more uniformly 
along the genomic coordinate. In this example, the 
largest component increases from 481 to 609 out of 
747 genomic bins, corresponding to an increase in 
$G$ from $0.64$ to $0.82$.
Although shuffling enhances the connectivity of 
chromosomal contact networks, the magnitude of this 
effect is considerably smaller than that observed in 
the fBM polymers studied above. In particular, at 
$\langle k\rangle=2$ and $\gamma=1$, the largest 
component in the fBM polymer comprises only about 
$7\%$ of the chain, compared with approximately 
$80\%$ in its length-preserving shuffle. In contrast, 
at a genomic resolution of 200~kb, the growth of the 
largest component in chromosomal networks is much 
closer to that in their randomized counterparts.




\section{Discussion}

In this work, we have addressed the problem of connectivity 
in folded polymers from the perspective of percolation 
theory. A characteristic feature of a polymer contact 
network, distinguishing it from conventional random graphs, 
is the dependence of the contact probability on the 
intrinsic coordinate of the nodes along the polymer contour. 
Our results suggest that there are two essential ingredients 
determining the connectivity of such networks: the 
distribution of contact lengths and the correlations 
between contacts arising from the spatial geometry of 
the folded chain.

The analysis of PPBNs reveals a special role of the contact 
exponent $\gamma=1$. At this value, the decrease in the 
probability of forming a contact with a distant monomer 
is compensated by the increasing number of potential 
contact partners within successive logarithmic intervals 
of contour separation. For $\gamma>1$, an increasing 
fraction of the contact budget is spent on connecting 
monomers within relatively short stretches of the chain. 
For $\gamma<1$, in contrast, contacts predominantly span 
contour distances comparable to the length of the chain, $N$. 
At $\gamma=1$, neither of these tendencies dominates: 
each logarithmic interval of contour separation contributes 
approximately equally to the mean contact degree.

Remarkably, $\gamma=1$ is also the largest contact exponent 
for which the connectivity of the independent-contact 
network approaches that of the Erd\H{o}s--R\'enyi graph, 
in which the nodes have no intrinsic polymer coordinate. 
Although the contact probabilities in a PPBN with 
$\gamma\leq1$ are nonuniform, the normalization at 
fixed mean degree ensures that all individual contact 
probabilities vanish in the thermodynamic limit. 
As a result, the degree distribution becomes Poissonian, and the network becomes locally tree-like. These properties provide a physical 
rationale for the recovery of ER-like percolation, with a critical mean degree 
$\langle k\rangle=1$. 
For $\gamma>1$, in contrast, contact probabilities at 
short contour separations remain finite, allowing for 
the formation of local cycles. The intrinsic 
one-dimensional geometry of the network thus remains 
relevant in the thermodynamic limit, as is also known 
from the theory of long-range percolation 
\cite{newman_schulman1986,aizenman1986,gori2017}. 
In this sense, the $1/s$ contact law is optimal: It 
allows a polymer contact network to approach the minimal 
ER percolation threshold without concentrating its 
contacts at the largest contour scales.

The special role of the exponent $\gamma=1$ becomes 
particularly apparent when we relate the contact 
statistics to the spatial geometry of the polymer. 
Within a mean-field approximation, the contact 
probability scales as $P(s)\sim R(s)^{-3}\sim s^{-3/d_f}$, 
where $d_f$ is the fractal dimension of the chain \cite{lieberman,halverson14}. 
Since a polymer with excluded volume in three-dimensional 
space cannot attain a fractal dimension greater than 
three across arbitrary large scales, this approximation imposes a lower bound $\gamma\geq1$ on the contact exponent. Although the 
PPBN recovers the ER limit for the entire range 
$0<\gamma\leq1$, only the marginal value $\gamma=1$ 
is compatible with this geometrical constraint. 
In this sense, compact polymer conformations with 
$d_f=3$ are optimal from the perspective of connectivity: 
in the absence of correlations between contacts, they 
attain the minimal percolation threshold of a random 
graph of unbonded monomers.

Spatial folding, however, complicates this picture by introducing correlations between individual contacts. Even in the case of $\gamma=1$, where the 
independent-contact network exhibits ER-like behavior, 
considerably more contacts are required to connect 
a given fraction of a spatial polymer. The origin 
of this difference can be understood by considering 
the formation of contacts between two polymer segments.
Once two monomers distant along the 
contour approach each other in space, their neighbors 
along the chain are also likely to be in spatial proximity. 
A single encounter between two segments may give 
rise to a whole patch of cyclic edges in the adjacency matrix. 
The formation of hierarchically organized contact 
clusters has been observed in simulations of polymer 
collapse with irreversible crosslinking 
\cite{astakhov18}, while the statistics of many-body 
contacts in Gaussian fractal polymers have been 
studied analytically \cite{polovnikov2019}. Here we demonstrate 
the consequences of these correlations for the global 
connectivity of the chain.


For a physical polymer with bounded bond lengths 
and hard-core excluded volume, macroscopic connectivity 
can always be achieved at a finite mean contact degree: 
a sufficiently large contact radius guarantees contacts 
at $s=2$, while excluded volume bounds the number of 
spatial neighbors independently of the chain length. 
This argument does not apply to phantom fBM polymers, 
whose bond lengths are unbounded and whose local 
coordination is not constrained by excluded volume. 
Whether their critical mean contact degree remains 
finite in the thermodynamic limit is an open question.

The above considerations are particularly intriguing 
in the context of interphase chromosome folding. 
A contact probability close to $P(s)\sim 1/s$ was 
already reported in the first Hi-C experiment 
\cite{lieberman} and has since been observed over 
a range of genomic scales in various eukaryotic cells. 
Within the mean-field picture, such 
contact scaling is characteristic of compact polymer 
conformations with $d_f=3$, which attain the minimal 
percolation threshold in the independent-contact 
approximation. One of the most compelling physical explanations for 
the emergence of such conformations is provided by 
polymer theory in the presence of topological constraints. 
The concept of a crumpled globule, originally introduced 
in the context of polymer collapse with suppressed 
strand passage \cite{grosberg88,grosberg93}, and the 
subsequent studies of melts of unknotted and 
nonconcatenated rings 
\cite{halverson11,Sakaue12,rosa14,grosberg14,halverson14}
demonstrate how topological constraints can lead to 
compact conformations with a hierarchical organization 
of polymer segments. The relevance of this physics 
to chromosome folding was put forward in \cite{rosa08,mirny11} and developed further 
in models of topologically stabilized polymers 
\cite{imakaev15,polovnikovsm18,polovnikov23prx}. 
Recent studies suggest that the topological state 
of chromosomes is itself actively regulated during 
the cell cycle through the interplay between loop 
extrusion, chromosome decondensation, and 
topoisomerase-II-mediated strand passage 
\cite{hildebrand24,dekker24}. Nevertheless, 
the extent to which topological constraints determine 
the folding statistics of interphase chromosomes 
and how they interplay with loop extrusion remains 
a matter of debate \cite{polovnikov-persp26}.

A somewhat different question is why such a mode of 
chromosome folding might be advantageous for the cell. 
It has been argued that the relatively unentangled 
organization of topologically constrained compact 
polymers facilitates the unfolding and rearrangement 
of individual chromosomal regions, making them 
accessible to the transcriptional machinery 
\cite{mirny11,rosa08}. Fractal folding also has 
important consequences for the dynamics of chromatin, 
including the dynamical coupling between distant 
genomic loci \cite{bruckner,polovnikovprl18,Harju26}. 

Our results suggest a complementary perspective based on the 
connectivity of chromosomal contact networks. Could 
the near-unit contact exponent $\gamma$ observed in chromatin 
represent a mode of folding that requires the minimum spatial contacts per locus to connect a chromosome globally? The spatial connectivity of distant 
genomic regions is important for long-range gene 
communication \cite{dekker16,mirnydekker21} and for 
processes involving the search for homologous DNA 
sequences during repair \cite{Renkawitz2013,dekker24}. Although 
our analysis does not address these processes directly, 
it seems plausible that the global connectivity of 
chromatin network is of functional significance.

In this context, the analysis of single-cell Hi-C 
maps reveals an interesting difference between 
chromosomal contact networks and the contact networks 
of spatial polymers considered here. While the 
randomization of chromosomal contacts enhances 
connectivity, the effect is much weaker than in 
the fBM polymers. At the genomic resolution of 
200~kb, the growth of the largest connected component 
in chromosomal networks is relatively close to that 
of the independent-contact reference. There are 
at least two possible reasons for this difference.

First, in contrast to the contact matrices obtained 
from our simulations, single-cell Hi-C maps capture 
only a subset of all spatial contacts present 
in a polymer conformation. The sparsity of experimental 
maps and the stochastic nature of contact detection 
are well-recognized limitations of single-cell Hi-C 
\cite{flyamer17,ulianov21,galitsyna21}. Moreover, a 
restriction fragment end can participate in only one 
ligation event, whereas a monomer in our spatial 
polymer model may simultaneously be in contact with 
several other monomers. 
The sensitivity of structural observables to incomplete 
contact sampling, however, is generally metric-dependent, as 
recently demonstrated for population-averaged Hi-C maps 
\cite{granovsky26}. 

Second, the connectivity of a polymer contact network 
depends on the scale at which its nodes are defined. 
At a genomic resolution of 200~kb, a node represents 
an extended chromatin segment, substantially larger 
than typical estimates of the Kuhn length and 
comparable in genomic extent to characteristic 
cohesin loop and entanglement lengths \cite{arbona17,polovnikov-starkov26,polovnikov-kardar25}. 
If the bin size exceeds the characteristic contour 
extent of a correlated contact patch, multiple 
microscopic contacts arising from the same spatial 
encounter may be represented by a single bin--bin 
edge, thereby reducing contact redundancy in the 
observed network. Much of the 
contact multiplicity discussed above is then lost 
upon coarse-graining and binarization of the contact 
matrix. At the same time, contacts formed by different 
parts of the same genomic bin become incident on a 
single node, even if these parts are not connected 
through microscopic folding contacts. Coarse-graining 
may therefore enhance the apparent connectivity of 
a spatial polymer and bring its contact network 
closer to the independent-contact description, as in PPBN.

Altogether, our results point to a physical distinction 
between the pairwise statistics of contacts in a polymer and 
the global connectivity these contacts provide. A contact 
probability close to $1/s$ allows distant regions 
of a polymer to be connected with a small number 
of independently placed contacts, whereas spatial 
correlations limit the efficiency of these contacts 
in connecting the chain. The interplay between these 
two effects, and its dependence on the scale of 
observation, may be important for understanding the 
organization of chromosomal contact networks.

\section*{Acknowledgements}

This work was supported by the Russian Science Foundation (Grant No. 25-13-00277). K.P. also acknowledges support from the Alexander von Humboldt Foundation.

\section*{Appendix}

\subsection*{Cycle rank of fractal polymer networks 
at small contact densities}

Here we generalize the derivation of 
Eq.~\eqref{eq:fbm_cycle_fraction} to arbitrary 
contact exponents $\gamma=3H$ of an fBM polymer.

Consider three monomers $i<j<l$ in an open chain 
of $N$ monomers, with successive contour separations 
$s=j-i$ and $t=l-j$. The displacement vectors
\begin{equation}
    \mathbf{u}=\mathbf{r}_j-\mathbf{r}_i,
    \qquad
    \mathbf{v}=\mathbf{r}_l-\mathbf{r}_j
\end{equation}
are jointly Gaussian, with the second moments
\begin{align}
    \langle\mathbf{u}^2\rangle &= b^2s^{2H},\\
    \langle\mathbf{v}^2\rangle &= b^2t^{2H},\\
    \langle\mathbf{u}\cdot\mathbf{v}\rangle
    &=\frac{b^2}{2}
    \left[(s+t)^{2H}-s^{2H}-t^{2H}\right].
\end{align}
The normalized correlation coefficient of the two 
successive displacements is therefore
\begin{equation}
    \rho_\gamma(s,t)=
    \frac{(s+t)^{2\gamma/3}
    -s^{2\gamma/3}-t^{2\gamma/3}}
    {2(st)^{\gamma/3}}.
    \label{eq:rho_fbm}
\end{equation}

In the limit of a small contact radius, the probability 
of forming two simultaneous contacts is determined 
by the joint Gaussian density at 
$\mathbf{u}=\mathbf{v}=0$ \cite{polovnikov2019},
\begin{equation}
    P_2(s,t)\simeq
    P(s)P(t)F_\gamma(s,t),
\end{equation}
where
\begin{equation}
    F_\gamma(s,t)=
    \left[1-\rho_\gamma^2(s,t)\right]^{-3/2}.
    \label{eq:F_gamma}
\end{equation}
The conditional probability of forming the third 
contact is given by Eq.~\eqref{eq:triangle_closure}. 
Hence, using $P(s)\simeq c_Ns^{-\gamma}$, the probability 
that the three monomers form a triangle is
\begin{equation}
    P_3(s,t)\simeq
    \frac{15}{32}
    \frac{c_N^2}{s^\gamma t^\gamma}
    F_\gamma(s,t).
    \label{eq:P3_general}
\end{equation}

Summing over all distinct triples of non-neighboring 
monomers, we obtain the expected number of triangles
\begin{equation}
    T\simeq\frac{15}{32}c_N^2 S_3(N,\gamma),
\end{equation}
where
\begin{equation}
    S_3(N,\gamma)=
    \sum_{\substack{s,t\geq2\\s+t<N}}
    \frac{N-s-t}{s^\gamma t^\gamma}
    F_\gamma(s,t).
    \label{eq:S3_gamma}
\end{equation}
Similarly, the expected number of contacts is
\begin{equation}
    m\simeq c_NS_2(N,\gamma),
\end{equation}
where
\begin{equation}
    S_2(N,\gamma)=
    \sum_{s=2}^{N-1}\frac{N-s}{s^\gamma}.
    \label{eq:S2_gamma}
\end{equation}
Since $\langle k\rangle=2m/N$, we can express 
the prefactor $c_N$ in terms of the mean degree,
\begin{equation}
    c_N\simeq\frac{N\langle k\rangle}{2S_2(N,\gamma)}.
\end{equation}

At small contact densities, the cycle rank is 
dominated by triangles. Consequently,
\begin{equation}
    f_{\rm cyc}\simeq\frac{T}{m}
    \simeq B_N(\gamma)\langle k\rangle,
    \label{eq:linear_cycle_rank}
\end{equation}
where
\begin{equation}
    B_N(\gamma)=\frac{15}{64}
    \frac{NS_3(N,\gamma)}{S_2^2(N,\gamma)}.
    \label{eq:B_gamma}
\end{equation}
Here and below, the cycle fraction is evaluated as 
the ratio of the ensemble-averaged cycle rank and 
the ensemble-averaged number of contacts. We first 
consider the low-density limit at fixed $N$ and 
then examine the large-$N$ asymptotics of the slope,
$B(\gamma)=\lim_{N\to\infty}B_N(\gamma)$.

\textbf{The case of $\gamma>1$}. The sums over contour separations 
converge in the limit of long chains. Thus,
\begin{equation}
    S_2(N,\gamma)\simeq N[\zeta(\gamma)-1],
\end{equation}
and
\begin{equation}
    S_3(N,\gamma)\simeq
    N\sum_{s,t=2}^{\infty}
    \frac{F_\gamma(s,t)}{s^\gamma t^\gamma}.
\end{equation}
Consequently,
\begin{equation}
    B(\gamma)=\frac{15}{64} \times
    \frac{\displaystyle
    \sum_{s,t=2}^{\infty}
    s^{-\gamma}t^{-\gamma}F_\gamma(s,t)}
    {[\zeta(\gamma)-1]^2}.
    \label{eq:B_gamma_gt1}
\end{equation}

For the ideal Gaussian chain ($\gamma=3/2$), 
successive displacement vectors are statistically 
independent, so that $\rho_{3/2}(s,t)=0$ and 
$F_{3/2}(s,t)=1$. The double sum factorizes, yielding
\begin{equation}
    B(3/2)=\frac{15}{64}.
\end{equation}
For weakly correlated displacements, the correction 
to this result is quadratic in the correlation 
coefficient,
\begin{equation}
    F_\gamma(s,t)=1+\frac{3}{2}\rho_\gamma^2(s,t)
    +O(\rho_\gamma^4).
\end{equation}
Thus, weak correlations between successive 
displacements have little effect on the slope 
of the cycle fraction.

\textbf{Marginal case $\gamma=1$}. The sum in Eq.~\eqref{eq:S2_gamma}
diverges logarithmically with the chain length,
\begin{equation}
    S_2(N,1)\simeq N\ln N.
\end{equation}
Since $\rho_1(s,t)$ depends only on the ratio $s/t$
and vanishes in the limits $s/t\to0$ and 
$s/t\to\infty$, the leading contribution to 
$S_3(N,1)$ comes from well-separated contour scales, 
for which $F_1(s,t)\simeq1$. In contrast, pairs of 
comparable contour separations contribute only a 
single logarithmic factor. Hence,
\begin{equation}
    S_3(N,1)\simeq N\ln^2N.
\end{equation}
Substituting these asymptotics into 
Eq.~\eqref{eq:B_gamma}, we recover the result 
derived in the main text,
\begin{equation}
    B(1)=\frac{15}{64}.
\end{equation}

\textbf{The case $\gamma<1$}. Here, the dominant contribution to 
the contact statistics comes from large contour 
separations. Replacing the sums by integrals, 
we obtain
\begin{equation}
    S_2(N,\gamma)\simeq
    \frac{N^{2-\gamma}}{(1-\gamma)(2-\gamma)}.
\end{equation}
Similarly, introducing the rescaled contour 
separations $x=s/N$ and $y=t/N$, we obtain
\begin{equation}
    S_3(N,\gamma)\simeq N^{3-2\gamma}I_\gamma,
\end{equation}
where
\begin{equation}
    I_\gamma=\int_0^1 dx\int_0^{1-x}dy\,
    \frac{(1-x-y)F_\gamma(x,y)}
    {x^\gamma y^\gamma}.
\end{equation}
Here we have used the fact that $F_\gamma(s,t)$
depends only on the ratio of the two contour 
separations. Introducing new integration variables 
$r=x+y$ and $u=x/(x+y)$, we can integrate over $r$ 
and reduce the expression for the slope to a 
single integral,
\begin{equation}
\begin{split}
    B(\gamma)=\frac{15}{64} \times
    \frac{(1-\gamma)(2-\gamma)^2}{2(3-2\gamma)}
    \times\\
    \int_0^1du\,
    \frac{F_\gamma(u,1-u)}
    {[u(1-u)]^\gamma}.
\end{split}
\label{eq:B_gamma_lt1}
\end{equation}

Numerical evaluation of Eqs.~\eqref{eq:B_gamma_gt1}
and \eqref{eq:B_gamma_lt1} yields 
$B(0.75)\approx 0.242$ and $B(1.25)\approx0.236$, 
respectively. Thus, for all four contact exponents 
considered, the asymptotic slope 
deviates by less than $4\%$ from the value $15/64 \approx 0.234$ 
obtained for the marginal polymer and the ideal 
Gaussian chain. This weak dependence on $\gamma$ 
provides a physical explanation for the nearly 
coincident cycle-fraction curves observed at small 
mean degrees in Fig.~3(b): the leading contribution 
to the cycle rank is governed primarily by the 
local geometry of spatial encounters rather than 
by the large-scale fractal properties of the chain.

\bibliography{refs}
\end{document}